\documentclass[11pt]{article}

\usepackage[margin=1in]{geometry}
\usepackage{amsmath,amssymb,mathtools}
\usepackage{booktabs,tabularx,array}
\usepackage[round,authoryear]{natbib}
\usepackage{hyperref}
\usepackage{graphicx}
\usepackage{tikz}
\usetikzlibrary{positioning}
\usepackage{microtype}
\usepackage{enumitem}
\usepackage{xcolor}

\hypersetup{
  colorlinks=true,
  linkcolor=blue!55!black,
  citecolor=blue!55!black,
  urlcolor=blue!65!black,
  pdftitle={Novel Physics-Inspired Trading Signals from OHLCV Data},
  pdfauthor={Wei Hao Khoong},
  pdfsubject={Causal physics-inspired trading rules from OHLCV data}
}

\setlist{nosep,leftmargin=1.5em}
\newcommand{\ind}{\mathbb{1}}
\newcommand{\clip}{\operatorname{clip}}
\newcommand{\sd}{\operatorname{sd}}
\newcommand{\Var}{\operatorname{Var}}
\newcommand{\Cov}{\operatorname{Cov}}

\title{Novel Physics-Inspired Trading Signals from OHLCV Data\\
\large Acceleration, Relative Rebound, Critical Slowing, Consensus, and Volume Propulsion}
\author{Wei Hao Khoong\\
\small \href{mailto:khoongweihao.data@gmail.com}{khoongweihao.data@gmail.com}\\
\small \href{mailto:khoongweihao@u.nus.edu}{khoongweihao@u.nus.edu}}
\date{20 November 2026}

\begin{document}
\maketitle

\begin{abstract}
This paper specifies six causal, long-only trading rules built from open, high, low, close, and volume (OHLCV) bars. The rules translate ideas from mechanics, stochastic dynamics, critical transitions, statistical physics, and volume-mediated price models into finite-window features and explicit entry and exit conditions. They comprise a volume-weighted candle-acceleration rule; an acceleration-gap adaptation of the coefficient-of-restitution (COR) dip-trading indicator; a normalized downside-excursion rule called Oscillator Well; a trend-gated persistence rule called Critical Slowing; a multihorizon sign-consensus rule called Spin Consensus; and a market-relative volume-force rule called Volume Propulsion. The paper distinguishes these operational rules from the physical or agent-based models that motivate their terminology. None is asserted to be a literal mechanical law, a calibrated physical model, or a proven source of excess return.

We report 512 selected walk-forward results for eight U.S. equity tickers, four intraday intervals, and equity and synthetic long-call modes. In equity mode, the physics-family median absolute maximum drawdown is 7.0--15.5 percentage points smaller than the RSI comparators across intervals, consistent with some downside-risk protection; its median returns and Sharpe ratios are lower at 15-minute, 30-minute, and one-hour intervals. In synthetic-call mode, median drawdown magnitude is 14--30 points smaller for the physics family, but still ranges from 62\% to 77.5\%; the 15-minute median return is 480.5\%, and median returns are negative at the other intervals. The option-mode runs were labelled OTM, but tuning selected ITM contracts in 53 of 256 rows. These results are exploratory: tuning maximized total return with zero fees and slippage, retuning cadence was selected on the same scored path, and the passive-return fields are not matched to the strategy evaluation window. Synthetic calls are valued using theoretical Black--Scholes marks without historical option quotes.
\end{abstract}



\section{Introduction}

Technical trading rules compress price history into a decision about exposure. This paper studies a family of rules that use analogies from physical and complex systems to organize those features: acceleration describes changes in a volume-weighted candle impulse; a potential well motivates a normalized excursion and reversal trigger; critical slowing motivates monitoring return persistence; spin consensus summarizes directional agreement across horizons; and propulsion describes candle pressure after accounting for benchmark movement. Such language can make the construction intuitive, but it does not imply that financial prices obey Newtonian mechanics, thermodynamic laws, or an equilibrium statistical-mechanics model.

The contribution is an explicit and reproducible specification of six OHLCV signal rules, their causal timing, their risk controls, and a nested time-ordered evaluation design. The rules are compared with established Relative Strength Index (RSI) and RSI Ratio comparators and buy-and-hold. The central questions are whether any proposed rule improves net out-of-sample risk-adjusted performance after realistic costs, whether its behavior persists across bar intervals and assets, and whether adaptive retuning helps after accounting for the additional model-selection step.

The novelty claim is deliberately narrow. To our knowledge, the exact feature combinations, thresholds, and state transitions specified below are new implementations relative to the papers cited here. The underlying analogies and broader families of financial applications are established. This is not an exhaustive search of all prior publications, patents, working papers, or commercial systems and therefore is not a guarantee of worldwide priority. The empirical results reported below are exploratory and do not establish persistent profitability.

The paper contributes in four ways:
\begin{enumerate}
  \item It turns six physics-inspired hypotheses into exact mathematical rules using standard OHLCV inputs and a same-interval broad-market benchmark where required.
  \item It separates formula inspiration from formula identity, especially for the earlier RSI-based COR indicator and its acceleration-gap adaptation.
  \item It defines a chronological tuning and walk-forward procedure in which each retuning cycle selects all signal and risk parameters using only the training prefix and applies them to the next block.
  \item It makes the limits of the analogies, synthetic option prices, data sources, and cadence selection explicit so that a positive backtest cannot be mistaken for evidence of a physical mechanism or a final deployment result.
\end{enumerate}

\section{Related work and positioning}

\subsection{Technical indicators and the COR antecedent}

Wilder introduced RSI as a smoothed comparison of average gains and losses \citep{wilder1978}. Classical studies have evaluated technical rules such as moving-average and trading-range rules, while later research documents time-series momentum across liquid futures \citep{brock1992,moskowitz2012}. These works provide context for the reference indicators; the present paper does not claim novelty for RSI or momentum.

The earlier COR strategy by Khoong, Tamele, and Bhattacharyya is an available SSRN working paper, not a peer-reviewed journal article. It defines a coefficient-of-restitution-inspired dip indicator from changes in the absolute difference between an asset's RSI and a market RSI around price dips \citep{khoong2026cor}. The present acceleration-gap version keeps the relative-gap expansion idea but replaces the RSI inputs with a volume-weighted candle-acceleration proxy. Since a ratio of absolute gap magnitudes has no sign, the updated rule separately requires positive asset acceleration and a rising asset close. This paper treats the earlier RSI-based COR indicator as its conceptual antecedent and does not reproduce the reported performance claims of that preprint.

\subsection{Physics and complex-systems inspirations}

The Candle Acceleration feature borrows the vocabulary of acceleration from classical mechanics, where acceleration is a time derivative of velocity \citep{taylor2005}. Its OHLCV definition is instead a dimensionless ratio of lagged candle-body-volume products. Oscillator Well is conceptually adjacent to mean-reversion and Ornstein--Uhlenbeck optimal-stopping work, which derives entry and exit levels from an explicitly modeled spread process, transaction costs, and objectives \citep{leungli2015}. Oscillator Well does not estimate that process and should be read as a distinct finite-window rule.

Critical Slowing draws on early-warning research showing that recovery rates and lag-one dependence can change as some dynamical systems approach a critical transition \citep{scheffer2009}. The finance-specific evidence is not settled: Diks, Hommes, and Wang find evidence before Black Monday but mixed or insignificant results before several later crises \citep{diks2019}. Our rule uses persistence as one regime gate and requires a separately measured positive trend. It is not a financial-crisis detector.

Spin Consensus adapts the language of magnetization and collective order from Ising-inspired financial-agent models, including the model of imitation, external news, and private information studied by Sornette and Zhou \citep{sornettezhou2006}. Our rule has no agents, interactions, temperature, Gibbs distribution, or estimated coupling parameter; it averages five deterministic signs of price changes at nested horizons.

Volume Propulsion is informed by work that treats volume as a force-like driver in price dynamics \citep{ohwadua2025} and by microstructure evidence linking order-flow imbalance to short-horizon price changes \citep{cont2014}. These are not equivalent sources. The proposed signal uses candle-body location and relative total volume because OHLCV bars do not identify signed market orders, queue imbalance, or market depth. The broad-market term is a beta-adjusted benchmark-return proxy, not a measured physical environment.

\subsection{Research questions and hypotheses}

The empirical analysis addresses three questions. First, do the six rules produce out-of-sample returns and Sharpe ratios that differ from the RSI and RSI Ratio comparators? Second, are any differences stable across bar intervals and the ticker set, rather than isolated to a selected asset or horizon? Third, does selecting a retuning cadence improve the compounded walk-forward objective relative to fixing the cadence in advance? The current files address the first two questions descriptively; they do not isolate the effect of cadence selection or establish results on an untouched terminal sample.

The null for each rule and asset-interval pair is that its net out-of-sample performance is not better than the designated reference under the chosen metric. The alternatives are evaluated empirically; no directional outcome is assumed. Since many strategies, intervals, assets, objectives, and parameter values are compared, the best selected score is exploratory unless confirmed on a terminal sample untouched by both signal-parameter and retuning-cadence selection. This caution follows the established data-snooping and backtest-overfitting literature \citep{sullivan1999,bailey2017}.

\section{Data, notation, and common execution rules}

\subsection{Bars and information timing}

For asset $i$ and bar index $t$, an observation contains open $O^i_t$, high $H^i_t$, low $L^i_t$, close $C^i_t>0$, and volume $V^i_t\geq0$. The benchmark is the SPDR S\&P 500 ETF (SPY), used as the S\&P 500 market proxy and aligned with the asset by timestamp. SPY is loaded for every experiment so that a market reference is available even when it is not part of the strategy signal. The supported intervals are one minute, 15 minutes, 30 minutes, one hour, four hours, and one day. A lookback of $N$ means $N$ bars at the selected interval, not a fixed number of calendar days. Four-hour bars can be aggregated from hourly observations; the aggregation convention and source feed must be held constant within an asset-benchmark pair.

Define log price and close-to-close log return as
\begin{equation}
  x^i_t=\log C^i_t,\qquad
  r^i_t=x^i_t-x^i_{t-1}=\log\!\left(\frac{C^i_t}{C^i_{t-1}}\right),\qquad
  U^i_t=\ind\{C^i_t>C^i_{t-1}\}.
\end{equation}
All six physics-inspired rules require $U^i_t=1$ to enter long. A stateful position is also closed on the first flat or down-close bar. Candle Acceleration and acceleration-gap COR additionally require strictly positive asset acceleration. This is a contemporaneous close-direction confirmation, not a forecast of the next bar.

Features are calculated after bar $t$ is complete. A command generated at $t$ is executed at the open of bar $t+1$. The same delay applies to an exit command. Invalid or undefined feature values produce no new entry. Where a rule has a stateful long position, its state is carried sequentially until an exit or a maximum holding limit.

The Yahoo Finance adapter supplies adjusted bars; Alpaca historical stock-bars data are available by symbol, time range, interval, and feed, including IEX data \citep{alpacabars2026}. A separate CSV feed is also admissible. Any empirical study must record the vendor, adjustment policy, exchange timezone, interval aggregation, and sample endpoints for every input. Asset and benchmark observations are joined by matching timestamps. Missing bars are not filled with future observations. Source-specific differences in adjustments, session coverage, and volume reporting are limitations and should be reported rather than silently combined.

Each result record reports the requested start and end boundaries together with the first and last timestamps actually shared by the ticker and SPY. The Yahoo end date is exclusive; the reported actual end timestamp is the last matched bar included. For CSV input without requested date arguments, the loaded sample bounds are reported. The ticker and SPY buy-and-hold returns use the loaded close values at those same first and last matched timestamps, so both references cover the same calendar span. Yahoo and Alpaca adjustment policies are recorded; for CSV inputs, the provider and corporate-action adjustment status must be documented. These full-sample references are distinct from a tuned strategy's holdout-only return or a walk-forward strategy's scored out-of-sample return.

\subsection{Signal state and direction}

The trading state is long or flat. Entry commands open long exposure, exit commands close it, and an intermediate or invalid observation leaves an existing state unchanged unless an explicit exit condition is met. There are no short positions. The common up-close condition is imposed both at entry and, for the four stateful physics rules, while a position remains active. The stateful rules also impose a maximum holding time. These constraints reduce the chance that a positive, unsigned indicator is misread as a directional signal; they do not guarantee a profitable next-bar move.

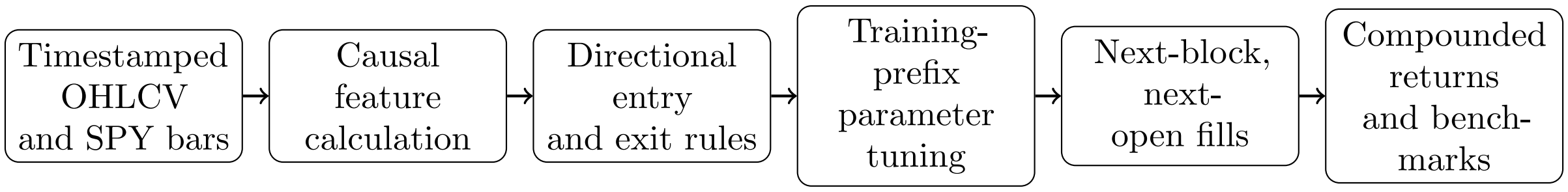
\begin{figure}[htbp]
\centering
\begin{tikzpicture}[
  node distance=0.26cm,
  box/.style={draw,rounded corners,align=center,text width=2.15cm,minimum height=0.96cm,font=\small},
  arr/.style={->,thick}
]
\node[box] (data) {Timestamped OHLCV\\and SPY bars};
\node[box,right=of data] (features) {Causal feature\\calculation};
\node[box,right=of features] (signal) {Directional entry\\and exit rules};
\node[box,right=of signal] (tune) {Training-prefix\\parameter tuning};
\node[box,right=of tune] (holdout) {Next-block,\\next-open fills};
\node[box,right=of holdout] (metrics) {Compounded returns\\and benchmarks};
\draw[arr] (data.east) -- (features.west);
\draw[arr] (features.east) -- (signal.west);
\draw[arr] (signal.east) -- (tune.west);
\draw[arr] (tune.east) -- (holdout.west);
\draw[arr] (holdout.east) -- (metrics.west);
\end{tikzpicture}
\caption{Signal and evaluation flow. At each walk-forward fold, tuning uses only the training prefix; the selected settings are applied to the next block, whose returns contribute to the compounded path.}
\label{fig:workflow}
\end{figure}

\section{Strategy definitions}

\subsection{Candle Acceleration}

Let the candle body be $B^i_t=C^i_t-O^i_t$, and define the volume-weighted body impulse proxy $Q^i_t=V^i_tB^i_t$. The feature available at bar $t$ is
\begin{equation}
  a^i_t=\frac{Q^i_{t-1}}{|Q^i_{t-2}|}
  =\frac{V^i_{t-1}(C^i_{t-1}-O^i_{t-1})}
         {V^i_{t-2}|C^i_{t-2}-O^i_{t-2}|},
  \label{eq:acceleration}
\end{equation}
provided the denominator is nonzero. The rule enters long if $a^i_t\geq K$, $a^i_t>0$, and $U^i_t=1$. A valid feature that fails an entry condition produces an exit command; an undefined feature produces no command.

The sign of $a^i_t$ comes from the lagged candle body. The additional $U^i_t$ condition requires the asset close to be rising at the signal time. The ratio is dimensionless with respect to a consistent choice of volume and price units, but it is not kinematic acceleration $d^2x/dt^2$. We call it candle acceleration as a feature label and interpret it as a relative, volume-weighted candle-impulse proxy. It does not measure signed order flow. A familiar analogy is pushing a loaded cart: a stronger push produces a larger speed change, and a push that strengthens from one instant to the next can indicate increasing motion. Here, a larger signed candle body on higher volume is only a coarse proxy for a stronger market impulse; the positive-acceleration and rising-close gates provide the direction check. No literal force or mass is measured.

\subsection{Acceleration-Gap COR}

For asset $i$ and aligned benchmark $b$, first calculate $a^i_t$ and $a^b_t$ by equation~\eqref{eq:acceleration}. Let
\begin{equation}
  d_t=|a^i_t-a^b_t|,\qquad
  COR^{(a)}_t=\frac{d_t}{d_{t-1}},\quad d_{t-1}>0.
  \label{eq:cor}
\end{equation}
The superscript $(a)$ distinguishes this acceleration-gap variant from the earlier RSI-gap COR indicator. The signal enters long only when $COR^{(a)}_t>\theta$, $a^i_t>0$, and $U^i_t=1$. A zero prior gap or missing feature makes the ratio undefined and the bar is ignored.

Because equation~\eqref{eq:cor} is a ratio of nonnegative gap magnitudes, $COR^{(a)}_t$ has no direction: a value above one says only that the magnitude of the asset-benchmark acceleration gap expanded. Positive asset acceleration and a rising close supply the separate directional checks. The coefficient is inspired by rebound and restitution language but is not the coefficient of restitution from collision mechanics, which is defined from relative velocities before and after impact \citep{taylor2005}. The connection to the earlier RSI-based COR paper is therefore conceptual and methodological, not formula identity \citep{khoong2026cor}.

The physical picture is a ball rebounding from a floor: the coefficient of restitution compares its separating speed after impact with its approach speed before impact. The market adaptation treats a dip and subsequent expansion in the asset's acceleration gap relative to SPY as a rebound-like event. Unlike a ball, a market bar has no measured impact surface or incoming and outgoing velocity pair; the ratio in equation~\eqref{eq:cor} is unsigned. The separate positive-acceleration and up-close conditions are therefore essential before taking a long position. This is an intuition for feature design, not a claim that prices obey collision mechanics.

\subsection{Oscillator Well}

Let $N$ be a lookback. The lagged local level, prior return scale, normalized displacement, and displacement change are
\begin{align}
  \mu_t &= \frac{1}{N}\sum_{j=1}^{N}x^i_{t-j},\\
  \sigma_{N,t}^{-} &= \sd(r^i_{t-N},\ldots,r^i_{t-1}),\\
  z_t &= \frac{x^i_t-\mu_t}{\sigma_{N,t}^{-}\sqrt{N}},\\
  \nu_t &= z_t-z_{t-1}.
\end{align}
The strategy enters when $z_t\leq-z_{\mathrm{in}}$, $\nu_t>0$, and $U^i_t=1$. It exits when $z_t\geq-z_{\mathrm{out}}$ or $U^i_t=0$, with $z_{\mathrm{in}}>z_{\mathrm{out}}\geq0$. Maximum holding time is $3N$ bars. The normalized displacement gives an approximate volatility-scaled distance below the recent log-price level; it is not a calibrated Gaussian tail probability. The well analogy motivates buying a downside excursion only after the displacement begins to recover. No potential, stiffness, equilibrium, or diffusion coefficient is estimated.

This is a new finite-window implementation adapted from the mean-reversion and OU timing literature, whose optimal entry and exit boundaries depend on an explicitly modeled spread process, costs, and stop-loss conditions \citep{leungli2015}. Oscillator Well does not reproduce that model, solve an optimal-stopping problem, or require the price series to be stationary. For a physical analogy, imagine a marble displaced toward the low side of a smooth bowl. The bowl's geometry makes the marble begin moving back toward the center after reaching an extreme. The rule looks for a large negative normalized price displacement whose measured change has turned upward, then exits closer to the recent level. Markets have no known bowl-shaped potential in this model: the analogy describes the sign pattern in $z_t$ and $\nu_t$, not an estimated restoring force.

\subsection{Critical Slowing}

Let $N$ be the main window and $q=\max(2,\lfloor N/4\rfloor)$. The lag-one return persistence, its recent change, the fast-to-slow volatility ratio, and a directionally scaled trend are
\begin{align}
  A_t &= \frac{\widehat{\Cov}_{N}(r^i_u,r^i_{u-1})}
                 {\widehat{\Var}_{N}(r^i_{u-1})},\\
  \Delta A_t &= A_t-A_{t-q},\\
  R_t &= \frac{\sd_N(r^i)^2}{\sd_{3N}(r^i_{\leq t-1})^2},\\
  m_t &= \frac{x^i_t-x^i_{t-N}}
              {\sd(r^i_{t-N},\ldots,r^i_{t-1})\sqrt{N}}.
\end{align}
The implementation uses rolling sample covariance and variance. The numerator of $R_t$ includes the current return; its denominator ends at $t-1$. A long entry requires
\begin{equation}
  A_t\geq a_{\min},\quad \Delta A_t>0,\quad R_t\geq1,
  \quad m_t\geq m_{\min},\quad U^i_t=1.
\end{equation}
An active position exits if $m_t\leq0$, $A_t<a_{\min}-0.05$, $R_t<0.8$, or $U^i_t=0$. Maximum holding time is $3N$ bars.

For an AR(1) process $y_t=\phi y_{t-1}+\epsilon_t$, with $0<\phi<1$, the e-folding persistence time is $\tau=-1/\log\phi$. The time grows as $\phi$ approaches one, motivating autocorrelation as a possible slowing indicator. The financial application is a hypothesis, not a transition diagnosis. The rule also requires a positive, volatility-scaled trend so that persistence alone cannot trigger a long. Prior financial-crisis tests report mixed evidence, which motivates conservative interpretation \citep{scheffer2009,diks2019}. A real-world illustration is a lake after a disturbance: if the ecosystem returns toward its prior state more slowly, successive observations can remain correlated for longer. In the market heuristic, rising lag-one persistence plays the role of a slower-recovery indicator, but the rule additionally requires a positive trend and up-close. This analogy does not identify a market equilibrium or forecast a financial transition.

\subsection{Spin Consensus}

For the five fixed horizons $\mathcal{H}=\{4,8,16,32,64\}$, define a directional spin and mean consensus by
\begin{equation}
  s_{h,t}=\operatorname{sign}(x^i_t-x^i_{t-h})\in\{-1,0,+1\},\qquad
  M_t=\frac{1}{5}\sum_{h\in\mathcal{H}}s_{h,t},\qquad
  \chi_t=1-M_t^2.
\end{equation}
The rule enters when $M_t\geq M_{\mathrm{in}}$, $\chi_t\leq\chi_{\max}$, and $U^i_t=1$. It exits when $M_t\leq M_{\mathrm{out}}$ or $U^i_t=0$, with $M_{\mathrm{out}}<M_{\mathrm{in}}$. Maximum holding time is 128 bars. All five horizons must be observed before the score is valid.

With nonzero signs, four positive horizons and one negative horizon give $M_t=0.6$. The bounded quantity $\chi_t$ is a deterministic disagreement proxy; it is not thermodynamic susceptibility, which is defined from ensemble fluctuations and temperature. The new signal adapts order-parameter language from Ising-inspired financial-agent models, but it does not reproduce their agent dynamics or claim evidence of herding \citep{sornettezhou2006}. One everyday analogy is compass needles in a magnetic domain: when most point the same way, the domain has stronger directional order; when they split, the net orientation weakens. Here, each nested price horizon casts one fixed directional vote and $M_t$ summarizes alignment. Unlike interacting spins, these votes do not exert forces on one another, and consensus is not evidence that investors are herding.

\subsection{Volume Propulsion}

This rule combines an asset candle-volume feature with a broad-market return feature. Define the bounded candle location and relative volume as
\begin{equation}
  b^i_t=\clip\!\left(\frac{C^i_t-O^i_t}{H^i_t-L^i_t},-1,1\right),\qquad
  v^i_t=\frac{V^i_t}{\operatorname{median}(V^i_{t-N},\ldots,V^i_{t-1})},
\end{equation}
where a zero candle range or volume baseline is invalid. Signed candle thrust, its rolling standardized value, a prior beta estimate, normalized benchmark drift, and net propulsion are
\begin{align}
  q^i_t &= b^i_t\log\!\left(1+\min(v^i_t,5)\right),\\
  F_t &= \frac{\operatorname{mean}_{N}(q^i)}{\sd_{N}(q^i)},\\
  \widehat\beta_t &= \clip\!\left(\frac{\widehat{\Cov}_{3N}(r^i_{u-1},r^b_{u-1})}
                                       {\widehat{\Var}_{3N}(r^b_{u-1})},-2,3\right),\\
  W_t &= \frac{\sum_{j=0}^{N-1}r^b_{t-j}}
               {\sd(r^b_{t-N},\ldots,r^b_{t-1})\sqrt{N}},\\
  G_t &= F_t-\widehat\beta_t W_t.
\end{align}
The prior beta uses up to $3N$ lagged paired returns, with at least $2N$ observations. The rule enters if $G_t\geq g_{\mathrm{in}}$, $F_t>0$, and $U^i_t=1$. It exits when $G_t\leq g_{\mathrm{out}}$ or $U^i_t=0$, and has a tuned maximum holding time.

The volume-propulsion interpretation adapts the premise that volume can act as a price-driving force, but uses candle location times relative total volume rather than the excess signed buy and sell volumes in the cited push-pull model \citep{ohwadua2025}. It also subtracts estimated beta exposure to normalized benchmark drift. OHLCV does not reveal order-flow imbalance or market depth; microstructure findings about those variables therefore motivate the question but do not validate this proxy \citep{cont2014}. The intended real-life comparison is a sailboat: a sail's push matters in the context of surrounding wind and current. A bullish candle body combined with unusually high volume is treated as an asset-specific thrust proxy, while the beta-adjusted SPY term represents the broad market current being removed. The data do not identify signed orders, actual pressure, or a fluid environment; both quantities are statistical proxies and their mechanical names are mnemonic only.

\subsection{Reference strategies}

The Relative Strength Index reference uses Wilder's smoothed average gain and loss. With $G_t=\max(C_t-C_{t-1},0)$ and $D_t=\max(C_{t-1}-C_t,0)$,
\begin{align}
  \bar G_t &= \frac{(N-1)\bar G_{t-1}+G_t}{N},\qquad
  \bar D_t = \frac{(N-1)\bar D_{t-1}+D_t}{N},\\
  RSI_t &= 100-\frac{100}{1+\bar G_t/\bar D_t}.
\end{align}
Its reference entry and exit thresholds are tuned from the grid in Table~\ref{tab:grid}. The RSI Ratio reference divides a 14-period RSI at the base interval by a 14-period RSI from a slower interval, aligned using the most recently completed slower bar. It enters above an entry threshold and exits below an exit threshold. This ratio is included as a multi-interval technical comparator; it is not represented as a new physics rule. Buy-and-hold is intended to be compared on the same evaluation dates and instrument, but the passive-return columns in the current result files use the full loaded sample and are not matched to the strategy scoring window; accordingly, they are not used for a direct performance claim below.

\section{Parameter search and evaluation design}

\subsection{Candidate grids}

Table~\ref{tab:grid} gives the discrete candidate values for each rule. A complete grid search tests every valid combination. The default signal parameters are also included. For tuning, every signal configuration is crossed with position fractions from 0.5 through 1.0 in increments of 0.1 and stop-loss fractions from 0.05 through 0.25 in increments of 0.05. Thus each valid signal configuration has 30 signal-and-risk combinations, and both risk parameters are refit at every walk-forward fold. In options mode, the search also crosses days to expiry $D\in\{14,30,60\}$, moneyness $m\in\{\mathrm{ITM},\mathrm{OTM}\}$, and volatility lookback $L\in\{20,30,60\}$ bars, giving 18 option configurations per signal-and-risk candidate. A user-specified baseline outside these values is added as a candidate. Candidates with logically inconsistent entry and exit thresholds are omitted.

\begin{table}[htbp]
\centering\small
\begin{tabularx}{\textwidth}{>{\raggedright\arraybackslash}p{0.20\textwidth} X}
\toprule
Strategy & Signal-parameter candidates \\
\midrule
Candle Acceleration & $K\in\{0,0.1,0.25,0.4,0.5,0.75,1,1.25,1.5,1.75,2,2.5,3,4\}$. \\
Acceleration-Gap COR & $\theta\in\{0.25,0.5,0.75,1,1.25,1.5,1.75,2,2.5,3,4,5,8\}$. \\
Oscillator Well & $N\in\{20,30,40,60,80\}$; $z_{\mathrm{in}}\in\{1,1.25,1.5,1.75,2\}$; $z_{\mathrm{out}}\in\{0,0.1,0.25\}$. \\
Critical Slowing & $N\in\{20,30,40,60,80\}$; $a_{\min}\in\{-0.1,0,0.1,0.2\}$; $m_{\min}\in\{0.1,0.25,0.4,0.5,0.75\}$. \\
Spin Consensus & $M_{\mathrm{in}}\in\{0.2,0.6,0.8\}$; $M_{\mathrm{out}}\in\{0,0.2,0.6\}$; $\chi_{\max}\in\{0.5,0.7,1.0\}$, subject to $M_{\mathrm{out}}<M_{\mathrm{in}}$. \\
Volume Propulsion & $N\in\{10,20,30,40\}$; $g_{\mathrm{in}}\in\{0.5,0.75,1,1.25\}$; $g_{\mathrm{out}}\in\{-0.25,0,0.25\}$; maximum hold $\in\{20,40,60\}$. \\
Relative Strength Index & Period $14$; buy threshold $\in\{25,30,35\}$; sell threshold $\in\{65,70,75\}$. \\
RSI Ratio & RSI period $14$; slower interval from $\{30,60,240,1440,10080\}$ minutes when above the base interval; entry ratio $\in\{1.1,1.2,1.3\}$; exit ratio $\in\{0.9,1.0\}$, subject to exit below entry. \\
\bottomrule
\end{tabularx}
\caption{Candidate signal grids. The slower RSI interval is filtered by the selected base interval. Risk-control candidates are crossed with each valid signal setting.}
\label{tab:grid}
\end{table}

The corresponding exhaustive parameter counts, including the 30 risk-control pairs, are 420 for Candle Acceleration, 390 for acceleration-gap COR, 2,250 for Oscillator Well, 3,000 for Critical Slowing, 540 for Spin Consensus after invalid hysteresis pairs are excluded, and 4,320 for Volume Propulsion. These counts are per training window and before any interval-specific removal of unavailable candidates.

The baseline signal settings are $K=1$ for Candle Acceleration; $\theta=1$ for acceleration-gap COR; $(N,z_{\mathrm{in}},z_{\mathrm{out}})=(40,1.5,0.25)$ for Oscillator Well; $(N,a_{\min},m_{\min})=(40,0,0.25)$ for Critical Slowing; $(M_{\mathrm{in}},M_{\mathrm{out}},\chi_{\max})=(0.6,0.2,0.7)$ for Spin Consensus; and $(N,g_{\mathrm{in}},g_{\mathrm{out}},\text{maximum hold})=(20,0.75,0,60)$ for Volume Propulsion. The RSI reference uses period 14 with thresholds 30 and 70. The RSI Ratio uses period 14, entry 1.2, exit 1.0, and the nearest available slower interval above the base interval. The baseline risk settings are $w=1.0$ and $\ell=0.10$.

The default search is exhaustive grid search. An optional tree-structured Parzen estimator (TPE) search samples categorical values from the same axes, is seeded for reproducibility, and uses 50 trials per strategy and training window, including the baseline candidate, unless another budget is specified \citep{akiba2019optuna}. Bayesian search is a computational approximation to the finite grid and need not evaluate every combination. Search method, trial budget, and seed are study metadata, not learned market parameters.

\subsection{Chronological tuning and single holdout}

For a single holdout experiment, observations are split in chronological order. The default split assigns 70\% of the observations to training and the final 30\% to holdout. For strategy $s$, objective $J$, and training set $D_{\mathrm{train}}$, the selected vector is
\begin{equation}
  \widehat\vartheta_{s,J}
  =\operatorname*{arg\,max}_{\vartheta\in\mathcal{G}_s}
    J\!\left(D_{\mathrm{train}};\vartheta\right),
\end{equation}
where $\vartheta$ includes signal parameters, position fraction, and stop loss; in options mode it also includes days to expiry, moneyness, and volatility lookback. The selected vector is then frozen and applied to the following holdout. The holdout is not used to tune signal parameters. If the same holdout is reused to select among many strategies, objectives, or cadence candidates, the reported best row is still subject to selection bias.

\subsection{Multi-pass walk-forward retuning}

Let the elapsed sample span be $T$ and candidate retuning fractions be $q\in\{0.05,0.10,0.20\}$ for the planned cadence comparison. When cadence is not searched, the default is $q=0.10$. For each $q$, the initial training period is $qT$ and each subsequent holdout block is approximately $qT$ in elapsed time. At fold $k$, training uses the expanding prefix available before that block. The complete signal, position-size, and stop-loss grid is retuned on that prefix; in options mode, DTE, moneyness, and volatility lookback are retuned at the same time. The winner is applied only to the next holdout block. The next fold expands training to include all prior observations and retunes every parameter again. Retuning is based on elapsed timestamps, not a fixed bar count, so sessions, weekends, and missing intervals affect the number of observations per block.

The retuning fraction itself is an outer candidate. Each candidate fraction receives a complete forward run, and the chosen fraction maximizes one objective computed over the entire compounded walk-forward path. Fold-level metrics are descriptive; they are not averaged or maximized to select the cadence. The portfolio starts with the same initial capital for each ticker and cadence, carries capital continuously across holdout blocks within a run, and retains the stop selected when an existing position was opened.

This cadence search consumes its walk-forward outcomes. Consequently, the best cadence score is a development estimate, not an unbiased final estimate. Confirmatory results require a terminal time segment untouched by selection of strategy, parameters, ticker universe, objective, or cadence. That terminal segment must be reserved before the final experiment and evaluated once after the design is frozen. If cadence is fixed in advance, it need not be searched on the confirmatory segment.

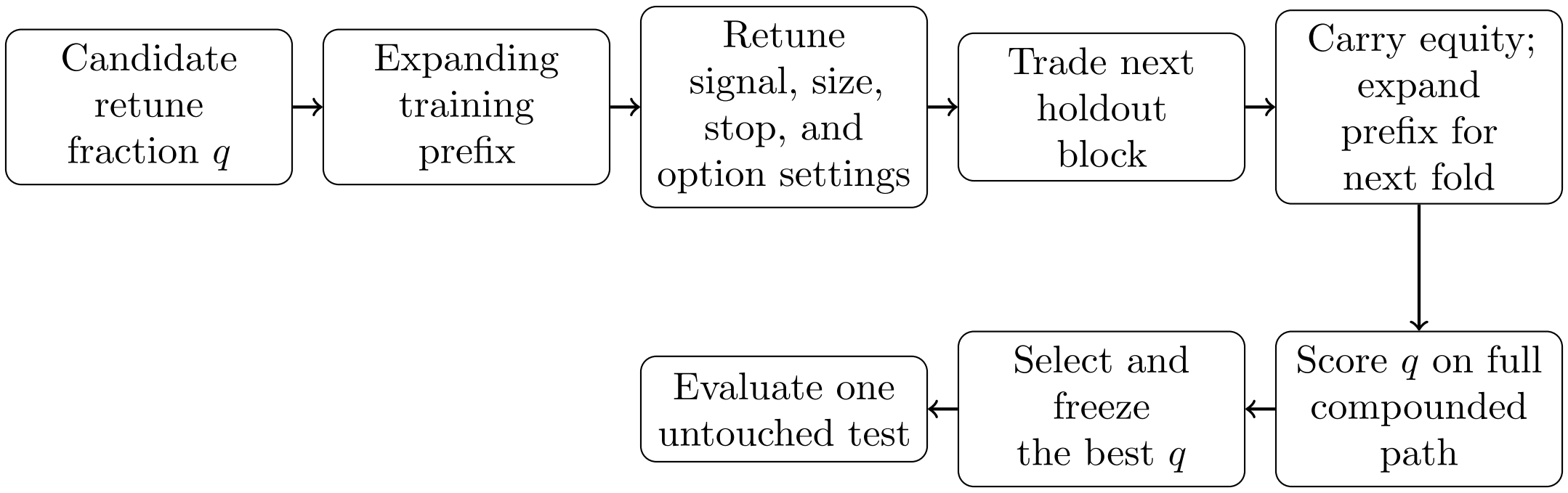
\begin{figure}[htbp]
\centering
\begin{tikzpicture}[
  node distance=0.27cm,
  box/.style={draw,rounded corners,align=center,text width=2.35cm,minimum height=0.96cm,font=\small},
  arr/.style={->,thick}
]
\node[box] (fraction) {Candidate retune\\fraction $q$};
\node[box,right=of fraction] (prefix) {Expanding training\\prefix};
\node[box,right=of prefix] (search) {Retune signal, size,\\stop, and option settings};
\node[box,right=of search] (next) {Trade next holdout\\block};
\node[box,right=of next] (portfolio) {Carry equity; expand\\prefix for next fold};
\node[box,below=1.15cm of portfolio] (score) {Score $q$ on full\\compounded path};
\node[box,left=of score] (select) {Select and freeze\\the best $q$};
\node[box,left=of select] (final) {Evaluate one\\untouched test};
\draw[arr] (fraction.east) -- (prefix.west);
\draw[arr] (prefix.east) -- (search.west);
\draw[arr] (search.east) -- (next.west);
\draw[arr] (next.east) -- (portfolio.west);
\draw[arr] (portfolio.south) -- (score.north);
\draw[arr] (score.west) -- (select.east);
\draw[arr] (select.west) -- (final.east);
\end{tikzpicture}
\caption{For each candidate $q$, repeat the top-row fold sequence until the sample ends. Then compare candidate objectives on their full compounded paths, freeze the selected design, and evaluate the untouched terminal test. The bottom row flows from right to left.}
\label{fig:walkforward}
\end{figure}

\subsection{Objectives and reported metrics}

Let $E_d$ be end-of-day portfolio equity and $r_d=E_d/E_{d-1}-1$, with the first observed daily return measured against initial capital $E_0$. The framework supports maximizing daily Sharpe annualized by $\sqrt{252}$, total return, or drawdown. The experiments reported here use maximum total return as the tuning objective; Sharpe and maximum drawdown are descriptive outcome metrics. The reported Sharpe is the zero-risk-free-rate form of the reward-to-variability ratio \citep{sharpe1966}:
\begin{align}
  S &= \sqrt{252}\,\frac{\overline r}{s_r},\\
  R_{\mathrm{total}} &= \frac{E_T}{E_0}-1,\\
  D_{\max} &= \min_t\left(\frac{E_t}{\max_{u\leq t}E_u}-1\right).
\end{align}
The minimum-drawdown objective ranks by $-|D_{\max}|$. A zero-variance daily return series or fewer than two usable daily returns yields a reported Sharpe of zero in the evaluation implementation. Result records also include ending equity, filled order legs, ticker and SPY buy-and-hold returns, and requested and actual date bounds. Buy-and-hold returns are computed as
\begin{equation}
  R_{\mathrm{BH}}^i=\frac{C^i_{t_1}}{C^i_{t_0}}-1,\qquad
  R_{\mathrm{BH}}^{\mathrm{SPY}}=\frac{C^{\mathrm{SPY}}_{t_1}}{C^{\mathrm{SPY}}_{t_0}}-1,
\end{equation}
where $t_0$ and $t_1$ are the first and last timestamps with valid closes for both instruments. The passive reference is unlevered and has no separately modeled transaction costs. Reported numeric results are rounded to two decimal places; return fields are stored as decimal fractions (for example, $0.12$ denotes a 12\% return).

Because strategy parameters and retuning cadence are selected using the same walk-forward paths summarized below, the reported metrics are development estimates. There is no untouched terminal test in the supplied files. Comparisons therefore include the full set of strategy-interval cells and are interpreted descriptively rather than as confirmatory evidence.

\subsection{Assets, benchmark, and options mode}

The primary asset class is listed equities and exchange-traded funds represented by OHLCV bars. Each ticker is evaluated independently in sequence with separate initial capital; the combined result set is not a capital-weighted multi-asset portfolio. The pre-registered ticker list must be fixed before the terminal evaluation. SPY supplies an aligned market reference for all experiments and is also used in acceleration-gap COR and Volume Propulsion. The other signal formulas use only the selected asset's bars, but their output records still include the SPY buy-and-hold comparison.

An optional secondary experiment replaces the underlying share position with a synthetic long call. It does not load historical option-chain data. A Black--Scholes European call value is calculated from underlying spot, a selected strike and expiry, a fixed risk-free rate, and annualized realized volatility estimated from a tuned rolling lookback \citep{blackscholes1973}. For the results reported here, the source files record $r_f=0.04$. In options-mode tuning, days to expiry are searched over $D\in\{14,30,60\}$ calendar days, moneyness over ITM and OTM, and volatility lookback over $L\in\{20,30,60\}$ bars; these three parameters are selected jointly with the signal, position-size, and stop-loss settings in each training fold. For intraday bars of length $\Delta$ minutes, annualization uses $252(390/\Delta)$ bars per year; daily data use 252. A newly opened contract uses the DTE and moneyness chosen for that fold; existing contracts retain their strike and expiry, while their theoretical marks use the fold-selected volatility lookback. For an underlying price $S_t$, the moneyness rule selects a synthetic strike $K_t=\mathcal{K}(S_t,m)$ on the requested ITM or OTM side at a conventional strike increment. With $T=D/365.25$ years and $B_\Delta=252(390/\Delta)$ for intraday bars (252 for daily bars), the fold-selected volatility estimate and call mark are
\begin{align}
  \widehat{\sigma}^{(L)}_t &= \operatorname{sd}(r_{t-L+1},\ldots,r_t)\sqrt{B_\Delta},\\
  d_{1,t} &= \frac{\ln(S_t/K_t)+\left(r_f+\tfrac12(\widehat{\sigma}^{(L)}_t)^2\right)T}
                   {\widehat{\sigma}^{(L)}_t\sqrt{T}},\\
  d_{2,t} &= d_{1,t}-\widehat{\sigma}^{(L)}_t\sqrt{T},\\
  C_t &= 100\max\!\left(S_t\Phi(d_{1,t})-K_t e^{-r_fT}\Phi(d_{2,t}),0\right).
\end{align}
The volatility window is rolling and causal. At each holdout fold, $D$, $m$, and $L$ are selected only from the training prefix; the selection does not use realized option quotes, since none are supplied.

The synthetic contract omits dividends, implied-volatility skew and term structure, bid-ask spreads, market depth, early exercise, and historical contract availability. Option-mode results are theoretical sensitivity analyses, not evidence of listed-options profitability. The primary conclusions will be based on equity mode.

\subsection{Costs, sizing, and risk controls}

Each single-ticker simulation begins with $100{,}000$ units of cash. The default transaction fee and adverse slippage are each five basis points per side. At entry, the selected position fraction $w$ is applied to available cash; equity share quantity is rounded down to whole shares. Stop loss $\ell$ is checked against the prior close relative to entry and, when triggered, is executed at the next open with the configured slippage and fee. A price gap can therefore produce a realized loss larger than $\ell$. No leverage or short sale is used. The tuned risk grid is $w\in\{0.5,0.6,0.7,0.8,0.9,1.0\}$ and $\ell\in\{0.05,0.10,0.15,0.20,0.25\}$; both are selected again at each training fold. In options mode, the risk grid is crossed with the 18 DTE-moneyness-volatility-lookback combinations described above.

\section{Empirical results}

\subsection{Sample and evaluation protocol}

The experiments and their results comprised of eight tickers (AAPL, AMZN, META, NFLX, NVDA, NVDL, TSLA, and TSLL), eight strategies (six physics-inspired rules and two RSI comparators), four intervals (15 minutes, 30 minutes, one hour, and four hours), and two modes (equity and synthetic calls). Data are attributed to Alpaca's IEX feed. The requested sample boundaries are 1 November 2025 to 1 November 2026; the loaded bars span 3 November 2025 through 30 October 2026. Scored walk-forward strategies begin on 14 January 2026 and end on 30 October 2026, after their initial training period. Each reported row is a selected result, not a raw fold. We aggregate across ticker-strategy rows using medians and positive-return shares; the physics family has 48 observations per interval and the RSI comparators have 16.

The runs used Optuna TPE with 50 trials per fold and seed 42, maximizing total return. Signal parameters, position size, stop loss, and the retune fraction were selected; candidate retune fractions were 0.05, 0.10, and 0.20. Thus Sharpe and drawdown below are outcomes, not the metrics that selected the reported parameters. In synthetic-call mode, days to expiry and volatility lookback were tuned from 14/30/60 days and 20/30/60 bars, respectively; the risk-free rate stored in these result files is 4\%. Although the files are labelled as OTM runs, the selected moneyness is ITM for 53 of 256 option-mode rows and OTM for 203, so the experiment is not a pure OTM-only comparison. All runs set fees and slippage to zero. The configured default of five basis points per side was therefore not applied.

The return, Sharpe, and drawdown fields were rounded to two decimal places in the source CSVs. Returns are stored as decimal fractions and are converted to percentages below. Consequently, row-level return precision is one percentage point; medians can fall between these increments. These descriptive summaries do not account for the dependence between strategies on the same ticker, and the eight symbols include leveraged products (NVDL and TSLL) related to NVDA and TSLA.

\subsection{Equity results}

The equity results do not support a general claim that the physics-inspired family outperforms the common technical comparators. At 15-minute, 30-minute, and one-hour intervals, median physics-family returns are 0.5\%, 1.5\%, and 1.0\%, respectively, compared with 13.0\%, 24.5\%, and 9.0\% for RSI and RSI Ratio. Median annualized Sharpe is also lower for the physics family at these intervals. At four hours, physics-family median return is 0.0\% and only 35.4\% of its rows are positive; RSI comparators have a -0.5\% median and a 50.0\% positive share. Within the six individual physics strategies, Critical Slowing has the strongest median equity return at 15 and 30 minutes (4.0\% and 4.5\%), while Volume Propulsion leads at one hour (3.5\%); none matches the leading RSI Ratio median at the first three intervals.

The clearest equity advantage is the drawdown profile. Physics-family median maximum-drawdown magnitudes range from 5.0\% to 7.0\%, versus 14.0\% to 20.5\% for the RSI comparators. The gap in family medians is 7.0--15.5 percentage points at every interval, equivalent to roughly 50--76\% smaller median drawdown magnitude relative to the comparator family. This consistent difference is evidence of some downside-risk protection in the measured maximum-drawdown metric, although it is a descriptive comparison of selected family medians rather than a causal estimate. In paired ticker-interval comparisons, a physics strategy exceeds the stronger of RSI and RSI Ratio on total return in 30 of 192 comparisons (15.6\%); the median paired difference is -29.5 percentage points. The return and Sharpe trade-off remains material: physics-family median Sharpe is 0.25, 0.30, 0.24, and -0.07 across the four intervals, compared with 0.67, 1.26, 0.78, and 0.20 for the RSI family.

\begin{table}[htbp]
\centering\small
\begin{tabular}{llrrrrr}
\toprule
Interval & Family & $n$ & Median return & Positive rows & Median Sharpe / MDD & $\Delta |\mathrm{MDD}|$ \\
\midrule
15 min & Physics-inspired & 48 & 0.5\% & 50.0\% & 0.25 / -7.0\% & 7.5 pp \\
        & RSI comparators   & 16 & 13.0\% & 68.8\% & 0.67 / -14.5\% & -- \\
30 min & Physics-inspired & 48 & 1.5\% & 56.3\% & 0.30 / -7.0\% & 8.5 pp \\
        & RSI comparators   & 16 & 24.5\% & 75.0\% & 1.26 / -15.5\% & -- \\
1 hour & Physics-inspired & 48 & 1.0\% & 52.1\% & 0.24 / -7.0\% & 7.0 pp \\
       & RSI comparators   & 16 & 9.0\% & 75.0\% & 0.78 / -14.0\% & -- \\
4 hours & Physics-inspired & 48 & 0.0\% & 35.4\% & -0.07 / -5.0\% & 15.5 pp \\
        & RSI comparators   & 16 & -0.5\% & 50.0\% & 0.20 / -20.5\% & -- \\
\bottomrule
\end{tabular}
\caption{Equity-mode family summaries. Median Sharpe is daily Sharpe annualized by $\sqrt{252}$; MDD is shown as a negative return. The final column is the RSI-family minus physics-family gap in median MDD magnitude; positive values indicate a smaller physics-family median drawdown.}
\label{tab:equity-results}
\end{table}

\subsection{Synthetic-call results}

The synthetic-call results are strongly interval-dependent. At 15 minutes, the physics family has a 480.5\% median return and a 72.9\% positive-row share, compared with -68.5\% and 31.2\% for the RSI comparators. Its median Sharpe is 1.70 versus 1.13, but the physics median maximum drawdown is still -77.5\%, and 83.3\% of its rows have drawdowns of at least 50\% (50.0\% are at least 80\%). One selected 15-minute Candle Acceleration row reports a 1,718,394\% total return with a -59\% maximum drawdown. This extreme outcome illustrates the sensitivity of long OTM-style exposure to synthetic option repricing and should not be read as a representative or executable return.

At 30 minutes, one hour, and four hours, physics-family median returns are -7.5\%, -20.0\%, and -40.0\%, respectively. Median drawdowns remain -75.0\%, -62.0\%, and -63.0\%. Across the four intervals, physics-family median drawdown magnitude is 14--30 percentage points smaller than for the RSI comparators. This relative protection is notable, but the remaining 62--77.5\% median drawdowns are severe and do not represent capital preservation. Physics strategies beat the stronger matched RSI comparator in total return in 73 of 192 ticker-interval comparisons (38.0\%), with a median paired return difference of -40.0 percentage points. Thus the 15-minute result is a distinct positive tail, not evidence of consistent cross-interval option performance. The option-mode drawdowns are materially worse than in equity mode, and the contracts are marked from a theoretical model without option-chain data, trading frictions, implied-volatility skew, or realistic liquidity.

\begin{table}[htbp]
\centering\small
\begin{tabular}{llrrrrr}
\toprule
Interval & Family & $n$ & Median return & Positive rows & Median Sharpe / MDD & $\Delta |\mathrm{MDD}|$ \\
\midrule
15 min & Physics-inspired & 48 & 480.5\% & 72.9\% & 1.70 / -77.5\% & 18.0 pp \\
        & RSI comparators   & 16 & -68.5\% & 31.2\% & 1.13 / -95.5\% & -- \\
30 min & Physics-inspired & 48 & -7.5\% & 39.6\% & 0.57 / -75.0\% & 14.0 pp \\
        & RSI comparators   & 16 & -27.0\% & 43.8\% & 0.93 / -89.0\% & -- \\
1 hour & Physics-inspired & 48 & -20.0\% & 39.6\% & 0.34 / -62.0\% & 30.0 pp \\
       & RSI comparators   & 16 & -47.0\% & 25.0\% & 0.62 / -92.0\% & -- \\
4 hours & Physics-inspired & 48 & -40.0\% & 20.8\% & -0.10 / -63.0\% & 26.0 pp \\
        & RSI comparators   & 16 & -7.0\% & 43.8\% & 0.74 / -89.0\% & -- \\
\bottomrule
\end{tabular}
\caption{Synthetic-call-mode family summaries. The drawdown gap is defined as in Table~\ref{tab:equity-results}. The source files tune moneyness, and 53 of 256 selected option rows are ITM despite the filenames' OTM label; absolute drawdowns remain large in both families.}
\label{tab:option-results}
\end{table}

\begin{figure}[htbp]
\centering
\includegraphics[width=\textwidth]{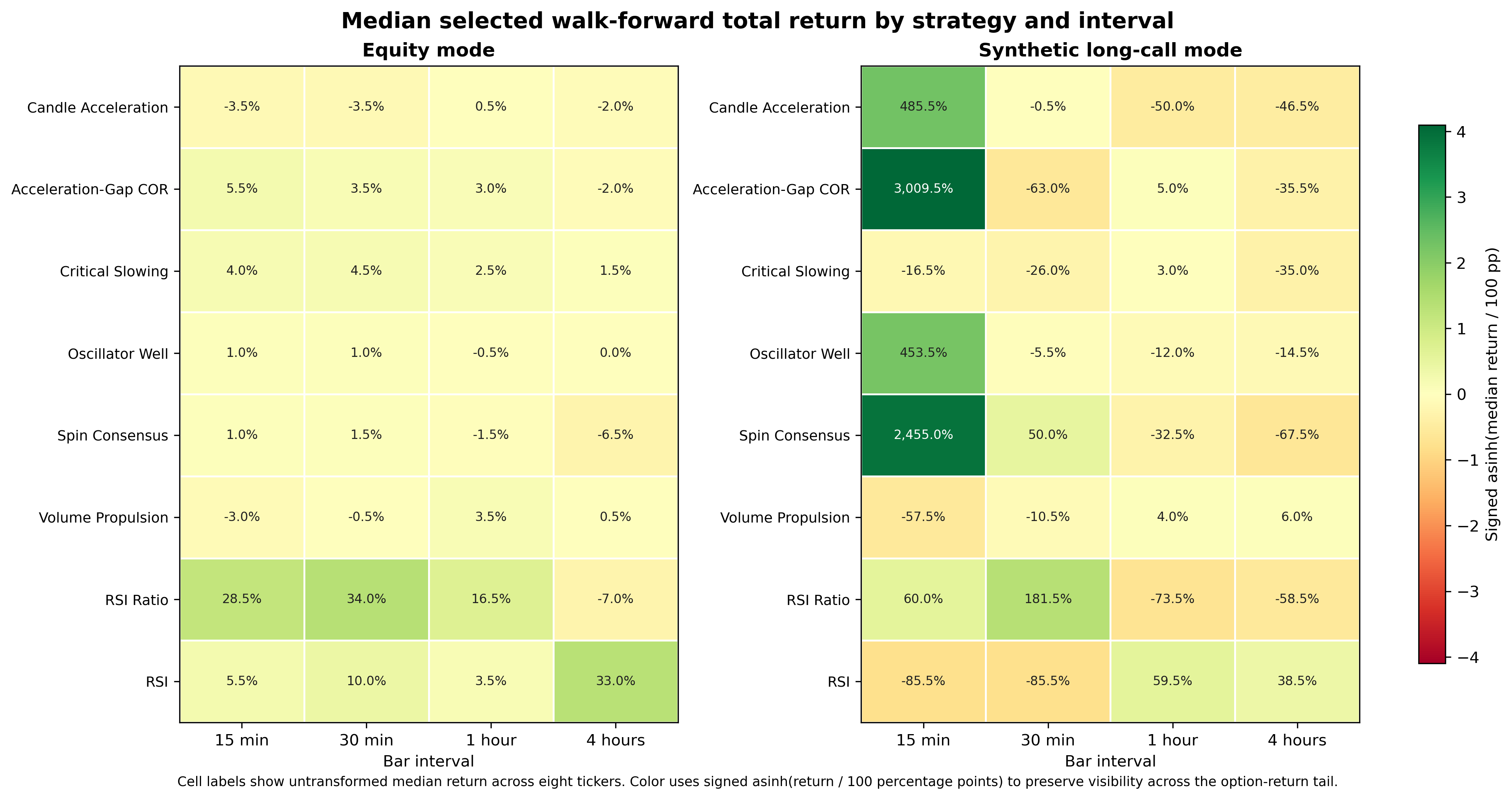}
\caption{Median selected walk-forward return by strategy and interval. The cell annotations show raw medians across eight tickers. Color uses a signed inverse-hyperbolic-sine transform to retain contrast across the large option-return range.}
\label{fig:return-heatmap}
\end{figure}

\begin{figure}[htbp]
\centering
\includegraphics[width=\textwidth]{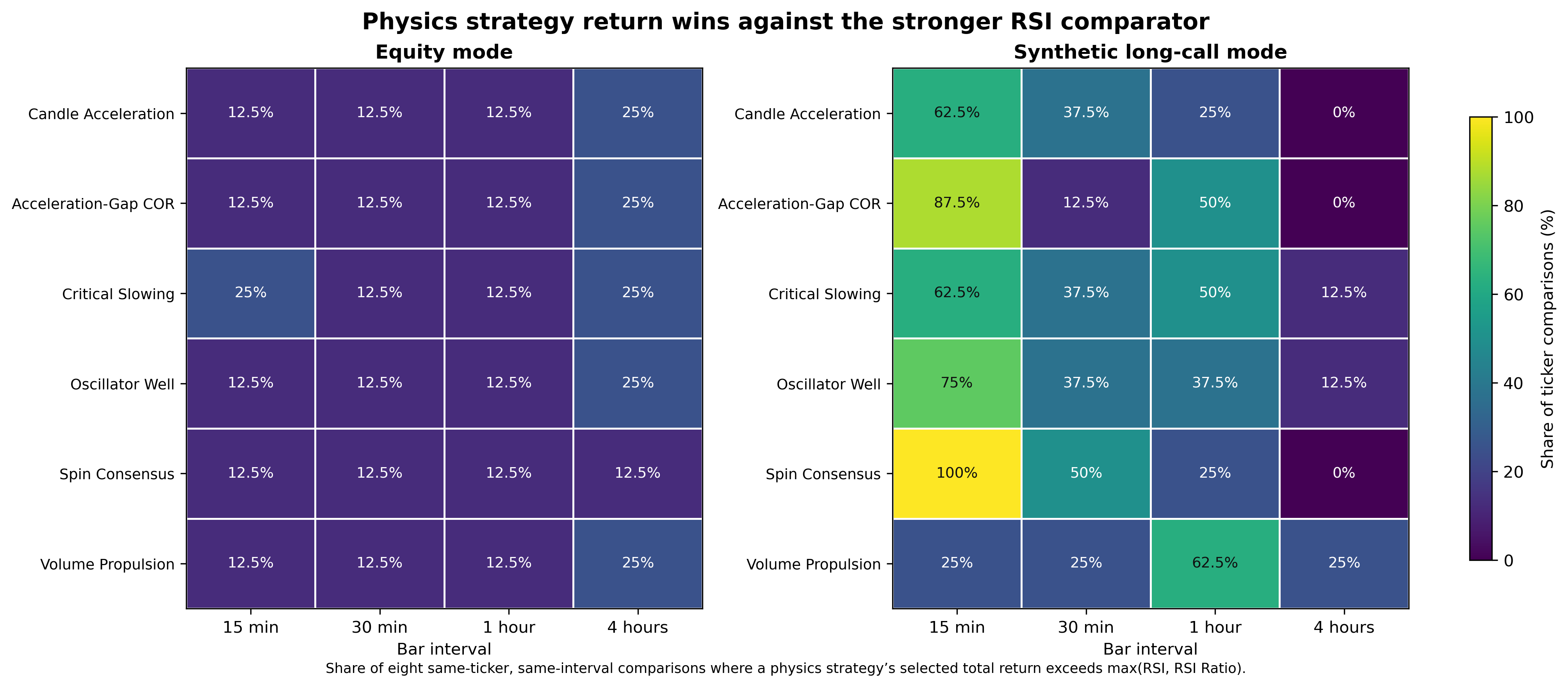}
\caption{Share of eight matched ticker comparisons in which a physics strategy's selected total return exceeds the larger of the RSI and RSI Ratio returns at the same interval.}
\label{fig:paired-rsi}
\end{figure}

\begin{figure}[htbp]
\centering
\includegraphics[width=\textwidth]{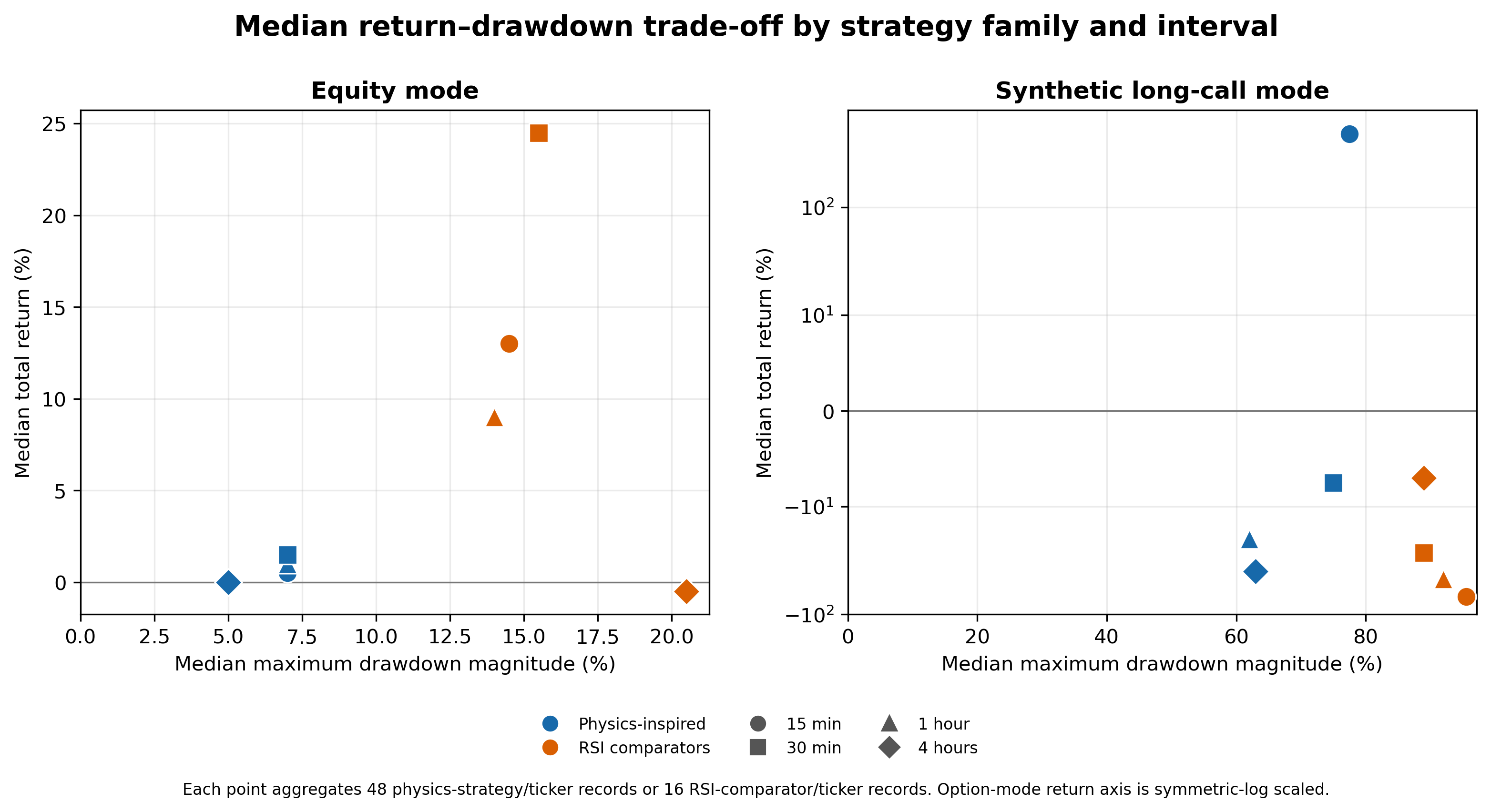}
\caption{Median total-return and maximum-drawdown trade-off by family and interval. Physics-family medians aggregate 48 strategy-ticker outcomes; RSI-family medians aggregate 16. The option return axis uses a symmetric-log scale.}
\label{fig:return-drawdown}
\end{figure}

\subsection{Benchmark alignment and interpretation}

The experimental results report a median buy-and-hold return of -10.0\% for the selected tickers and +12.0\% for SPY. These passive returns span approximately 3 November 2025 to 30 October 2026, while strategy scores begin on 14 January 2026. Since the windows differ, those numbers cannot support a strategy-versus-buy-and-hold claim. In options mode, the passive fields also describe the underlying ticker and SPY, not synthetic calls. A valid benchmark comparison requires recalculating both passive returns from the first and last scored timestamps for each ticker and interval, and comparing synthetic options only with a clearly defined option benchmark.

The results do not establish that the physics-inspired strategies outperform buy-and-hold or standard technical indicators. At the family-median level, however, they show smaller absolute maximum drawdowns than the RSI comparators at every tested interval in both modes. This pattern is consistent with some downside-risk protection, traded against lower median return and Sharpe in equity mode and still-large losses in synthetic-call mode. No significance tests are reported: the ticker panel is small, rows are dependent, and the selected cadence and parameters are evaluated on the same walk-forward paths. A confirmatory study should freeze strategy, universe, moneyness, objective, and cadence in advance; include realistic costs; report matched-window passive benchmarks; and reserve a terminal period untouched by all selection.

\section{Limitations and interpretation}

The analogies are feature-design heuristics. The acceleration ratio lacks physical units and does not measure velocity change in market price. The COR name is inherited from a rebound analogy, while the defined coefficient is a ratio of relative-acceleration gap magnitudes. The Oscillator Well uses a rolling mean and volatility scale without estimating a potential or an OU process. Critical Slowing borrows early-warning statistics, but financial return dynamics can violate the assumptions that make those statistics informative. Spin Consensus is a finite set of price-direction signs, not a system of interacting investors. Volume Propulsion uses aggregated total volume, not buyer-initiated volume, and its benchmark adjustment can be unstable when benchmark variance is small.

The reported evaluation has eight tickers, includes two leveraged funds, and covers only four intraday intervals. Parameters and retuning cadence were selected using the same scored walk-forward paths; cadence selection therefore adds another layer of selection bias. The optimizer maximized total return with 50 TPE trials per fold. Fees and slippage were set to zero, so reported equity results are gross and will overstate performance relative to any frictional implementation. Note that a terminal test, realistic execution costs, and broader independent assets are needed before the strategy family can be judged confirmatorily. Historical bars also omit queue position, intrabar path, market impact, and execution uncertainty beyond the next-open convention.

The passive-reference fields cover the full loaded date range rather than the scored strategy dates, and options-mode passive returns refer to underlying shares. These results therefore do not furnish a matched test against buy-and-hold. In addition, the option tests rely on theoretical Black--Scholes marks, a fixed 4\% rate, selected volatility lookbacks, and a selected ITM/OTM mix; they omit historical implied volatility, contract availability, spreads, liquidity, dividends, skew, and early exercise. Very large option returns are especially sensitive to these assumptions and to the parameter-selection process.

The study asks whether the rules survive evaluation; it does not presume that physics vocabulary creates predictive information. In this sample, the lower family-median maximum-drawdown magnitudes in both modes suggest a downside-risk benefit worth testing, while the equity return shortfall relative to RSI comparators and the fragile 15-minute synthetic-call outcome remain important counterevidence. Both patterns require independent evaluation.

\section{Conclusion}

This paper defines six physics-inspired trading rules in terms of causal OHLCV features and explicit long-only state transitions. It distinguishes the acceleration-gap COR rule from the earlier RSI-based COR indicator and frames the other rules as new implementations adapted from cited work on mean reversion, critical transitions, Ising-like market models, and volume-mediated price dynamics. The multi-pass design retunes signal and risk parameters at each fold and selects retuning cadence on the aggregate compounded walk-forward objective.

In the supplied experiments, physics-family median absolute maximum drawdown is consistently smaller than the RSI-comparator median at all four intervals: by 7.0--15.5 percentage points in equity mode and 14--30 points in synthetic-call mode. This pattern suggests some downside-risk protection as measured by peak-to-trough loss. It does not remove the return trade-off: equity median returns and Sharpe are generally lower than those of RSI and RSI Ratio, while option-mode median drawdowns remain between 62\% and 77.5\% despite the relative improvement. Zero costs, same-path parameter and cadence selection, selected ITM contracts within files labelled OTM, and theoretical option prices further limit interpretation. The current evidence supports continued testing of specific rules and intervals, not a general claim of profitable or superior physics-inspired trading. A matched benchmark and untouched terminal test are required before any such claim.

\appendix
\section{Derivations and interpretation of the feature scales}

\subsection{Acceleration and relative-gap expansion}

The Candle Acceleration feature is a ratio of signed current impulse proxy to the magnitude of the prior impulse proxy. If volume and candle body use consistent units across the two bars, then the common volume-price units cancel. The sign is inherited from $Q^i_{t-1}$, so a negative body on the numerator bar yields $a^i_t<0$ whenever volume is positive. The strict condition $a^i_t>0$ plus $U^i_t=1$ is therefore a directional conjunction; the threshold $K$ alone is not sufficient.

For the COR variant, $d_t\geq0$ and $COR^{(a)}_t=d_t/d_{t-1}$. Hence
\begin{equation}
  COR^{(a)}_t>1\iff d_t>d_{t-1},
\end{equation}
when $d_{t-1}>0$. It follows directly that this inequality says the relative acceleration gap expanded, not that the asset accelerated upward. The separate sign and up-close filters are mathematically necessary to make a long-only direction rule.

\subsection{Potential-well normalization}

Under the simplified benchmark of independent returns with variance $\sigma^2$, the variance of an $N$-bar sum is $N\sigma^2$. Thus scaling a price displacement by $\sigma\sqrt{N}$ gives an approximate dimensionless distance:
\begin{equation}
  \Var\!\left(\sum_{j=1}^{N}r_{t-j}\right)=N\sigma^2
  \quad\Longrightarrow\quad
  \frac{x_t-\mu_t}{\widehat\sigma_t\sqrt{N}}
  \text{ is approximately standardized under that benchmark.}
\end{equation}
Autocorrelation, changing volatility, and estimation error invalidate a literal Gaussian interpretation. Oscillator Well uses this scale to compare excursions across assets and intervals, not to assign a calibrated probability.

\subsection{Critical-slowing persistence time}

For $y_t=\phi y_{t-1}+\epsilon_t$ with $0<\phi<1$, the lag-$k$ autocorrelation is $\phi^k$. Define the e-folding time $\tau$ by $\phi^\tau=e^{-1}$. Taking logarithms yields
\begin{equation}
  \tau=-\frac{1}{\log\phi},\qquad
  \lim_{\phi\to1^-}\tau=+\infty.
\end{equation}
This motivates monitoring persistence, but does not show that stock returns have an approaching critical transition. The strategy's additional variance ratio and trend conditions are design choices that require separate empirical validation.

\subsection{Spin-consensus interpretation}

For five nonzero spins with $k$ positive and $5-k$ negative horizons,
\begin{equation}
  M_t=\frac{k-(5-k)}{5}=\frac{2k-5}{5}.
\end{equation}
Thus $k=4$ gives $M_t=0.6$ and $k=5$ gives $M_t=1$. Since $\chi_t=1-M_t^2$, the disagreement proxy is zero under unanimous signs and reaches one when the mean sign is zero. This bounded algebraic property does not make $\chi_t$ a thermodynamic susceptibility.

\subsection{Propulsion proxy and market adjustment}

The candle-location term $b_t$ lies in $[-1,1]$ when the high-low range is positive. Relative volume $v_t$ is normalized by its prior rolling median and capped before the logarithm, so the thrust $q_t$ increases with positive candle location and elevated relative volume while limiting the contribution of an extreme volume ratio. The standardized $F_t$ is dimensionless when its rolling scale is positive. The net feature $G_t=F_t-\widehat\beta_tW_t$ subtracts a benchmark drift scaled by an estimated asset beta. The terms are constructed proxies, not forces in a physical unit system.

\end{document}